\pdfoutput=1
\documentclass[10pt,conference]{IEEEtran}
\usepackage{cite}
\usepackage{amsmath,amssymb,amsfonts}
\usepackage{booktabs}
\usepackage{pifont}
\usepackage{graphicx}
\usepackage{textcomp}
\usepackage{placeins}
\usepackage{xcolor}
\usepackage[hyphens]{url}
\usepackage{fancyhdr}
\usepackage{array}
\usepackage{algorithm}
\usepackage{algorithmic}
\usepackage{balance}
\usepackage{stfloats}
\usepackage{tikz}
\usetikzlibrary{arrows.meta,backgrounds,fit}
\usepackage{hyperref}

\hypersetup{
  colorlinks=true,
  linkcolor=black,
  citecolor=black,
  urlcolor=black,
  pdftitle={Composable Performance Modeling for Coupled Program Transformation and Kernel Scheduling on Multi-Engine NPUs},
  pdfauthor={Yufan Du, Chengyue Wang, Zifan He, Jason Cong}
}

\title{Composable Performance Modeling for Coupled Program Transformation and Kernel Scheduling on Multi-Engine NPUs}
\author{\IEEEauthorblockN{Yufan Du, Chengyue Wang, Zifan He, and Jason Cong$^{*}$}
\IEEEauthorblockA{University of California, Los Angeles\\
\texttt{yufandu@g.ucla.edu}, \texttt{cong@cs.ucla.edu}}}

\begin{document}

\maketitle
{\renewcommand{\thefootnote}{\fnsymbol{footnote}}%
\footnotetext[1]{Corresponding author: Jason Cong. Accepted to IEEE HPCA 2027.}}

\begin{abstract}
Multi-engine NPUs expose explicit DMA, software-managed scratchpad, and tensor, vector, and scalar engines. Scheduling directly controls movement overlap and engine utilization, yet its best choice depends on \emph{program transformations}---tiling, loop order, hoisting, and mapping---that determine operations, dependencies, and buffer lifetimes. On Trainium~2, legal schedules for one transformation span \(3.3\times\) in latency, and transformation rankings change with scheduling policy. Existing search typically scores transformations without optimizing their induced schedules, while profiling every transformation--schedule pair requires generation, compilation, and device execution.

We present STEP, a framework that couples program transformation and kernel scheduling through a \emph{composable performance model}. For each transformed kernel, STEP constructs a directed acyclic graph (DAG) of DMA and compute operations, synthesizes a legal multi-engine schedule, and derives full-kernel latency, engine utilization, and scratchpad pressure by composing pre-characterized operation costs under dependency and capacity constraints. The modeled operations retain their transformation provenance, allowing attributed bottlenecks to guide the next transformation update. Across validation workloads, the model preserves candidate rankings while evaluating candidates \(859\times\) faster than profiling on geometric mean (\(485\)--\(1{,}642\times\)). A shared optimization core supports AWS Trainium~2 and Google TPU~v5e/v6e through compact performance-and-constraints tables and thin code-generation backends. STEP outperforms vendor compilers by \textbf{2.1\(\times\)}, \textbf{1.4\(\times\)}, and \textbf{1.3\(\times\)} geomean, exceeds NKI-ported academic baselines by \textbf{1.2\(\times\)} to \textbf{2.5\(\times\)}, and on full-model Qwen-8B serving improves TTFT by up to \textbf{2.3\(\times\)} and decode throughput by up to \textbf{1.8\(\times\)}.
\end{abstract}

\section{Introduction}
\label{sec:introduction}

Neural processing units (NPUs) increasingly serve production AI workloads, including through Google TPUs and AWS Trainium~\cite{google-cloud-tpu,aws-trainium-customers}. Unlike accelerators that hide much of execution behind hardware-managed caches and issue, these NPUs expose DMA, software-managed scratchpad, and distinct tensor, vector, and scalar engines~\cite{google-cloud-tpu,vnpu,aws-neuroncore-v3,huawei-ascend-arch}. A compiler must therefore decide both how to transform a program---its memory tiles, loop order, operand reuse, and engine mapping---and how to schedule the resulting operations across engines and buffers.

\textbf{Scheduling is a first-order performance decision.} With movement and engine issue exposed, schedule choices control DMA/compute overlap, cross-engine concurrency, and how many tiles fit in scratchpad at once. In our Trainium~2 attention study, changing only cross-tile scheduling spans \(3.3\times\) in latency and raises Vector Engine activity from roughly 30\% to 90\%. Thus, selecting a program transformation alone does not determine the kernel's performance.

\textbf{But scheduling cannot be chosen independently of the transformation.} Tiling, loop order, hoisting, and mapping change the operations, dependencies, engine assignments, and buffer lifetimes that define the legal schedules. Coarse tiles can improve reuse yet consume the scratchpad needed for overlap; fine tiles can expose concurrency while increasing movement and dispatch. As our controlled sweep shows, the best transformation depends on how it can be scheduled. A schedule-agnostic score can therefore rank candidates incorrectly.

The challenge is to search this coupled space without profiling every transformation--schedule pair, each of which requires generation, compilation, and device execution. We observe that the same explicit interface also exposes the information needed to model these candidates: operations, dependencies, engine assignments, and buffer lifetimes. STEP composes characterized operation costs under those constraints to estimate full-kernel latency and resource pressure. Because each modeled operation retains its originating transformation, the model can explain a candidate's bottleneck and guide the next update, not merely assign a scalar score.

\begin{figure*}[t]
    \centering
    \begin{minipage}[t]{0.225\textwidth}
        \centering
        \includegraphics[width=\linewidth,height=1.20in,keepaspectratio]{\detokenize{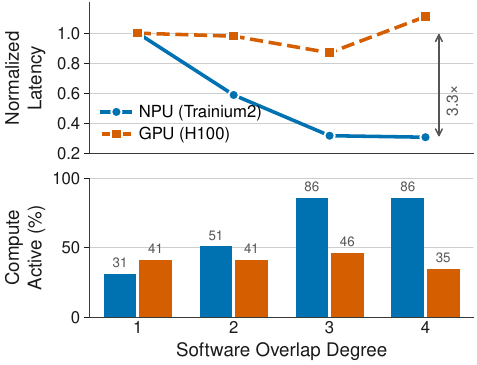}}
        \vspace{-0.06in}
        {\footnotesize (a) Overlap sensitivity.\par}
    \end{minipage}
    \hfill
    \begin{minipage}[t]{0.225\textwidth}
        \centering
        \begin{tikzpicture}
            \node[inner sep=0] (anova) {\includegraphics[width=\linewidth,height=1.20in,keepaspectratio]{\detokenize{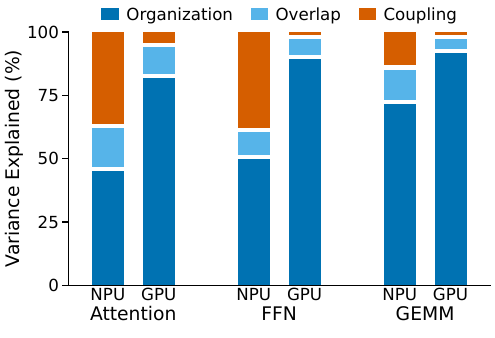}}};
            \node[
                anchor=north east,
                outer sep=0pt,
                inner xsep=1pt,
                inner ysep=0.5pt,
                minimum width=0.81\linewidth,
                minimum height=0.068\linewidth,
                fill=white
            ] at (anova.north east) {\fontsize{3.9}{4.1}\selectfont\sffamily
                \textcolor[RGB]{0,114,178}{\rule{4pt}{3.5pt}}~Transformation\hspace{2pt}
                \textcolor[RGB]{86,180,233}{\rule{4pt}{3.5pt}}~Scheduling\hspace{2pt}
                \textcolor[RGB]{213,94,0}{\rule{4pt}{3.5pt}}~Interaction};
        \end{tikzpicture}
        \vspace{-0.06in}
        {\footnotesize (b) ANOVA decomposition.\par}
    \end{minipage}
    \hfill
    \begin{minipage}[t]{0.225\textwidth}
        \centering
        \includegraphics[width=\linewidth,height=1.20in,keepaspectratio]{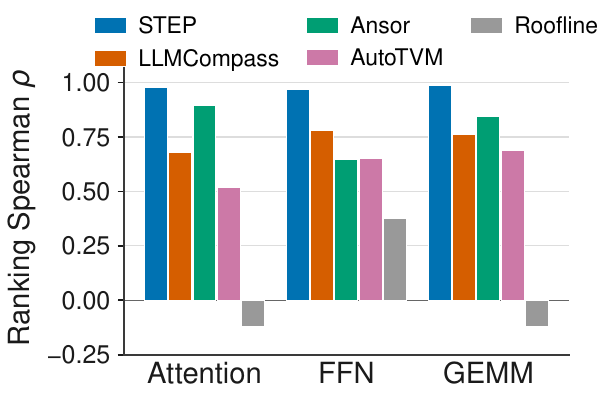}
        \vspace{-0.06in}
        {\footnotesize (c) Ranking fidelity.\par}
    \end{minipage}
    \hfill
    \begin{minipage}[t]{0.260\textwidth}
        \centering
        \resizebox{0.98\linewidth}{!}{%
        \begin{tikzpicture}[
            x=1cm,y=1cm,
            flow/.style={-{Latex[length=1.5mm]},line width=0.65pt},
            feedback/.style={-{Latex[length=1.5mm]},line width=0.75pt,draw=green!55!black},
            scalarfeedback/.style={-{Latex[length=1.5mm]},line width=0.65pt,draw=gray!70},
            cbox/.style={draw=blue!65!black,fill=blue!4,rounded corners=1.5pt,minimum width=1.00cm,minimum height=0.54cm,align=center,inner sep=1pt,line width=0.65pt},
            xboxnpu/.style={draw=violet!75!black,fill=violet!5,rounded corners=1.5pt,minimum width=1.08cm,minimum height=0.54cm,align=center,inner sep=1pt,line width=0.65pt},
            sbox/.style={draw=orange!85!black,fill=orange!5,rounded corners=1.5pt,minimum width=1.28cm,minimum height=0.54cm,align=center,inner sep=1pt,line width=0.65pt}
        ]
            \filldraw[fill=gray!5,draw=gray!45,rounded corners=2pt] (-0.05,1.22) rectangle (5.50,2.58);
            \filldraw[fill=green!3,draw=green!50!black,rounded corners=2pt] (-0.05,-0.34) rectangle (5.50,1.19);

            \node[font=\bfseries\fontsize{6.5}{7}\selectfont,anchor=west] at (0.14,2.43) {Aggregate Cost Model};
            \node[cbox] (go) at (0.75,1.93) {\shortstack[c]{\small\(X\)\\[-2.5pt]\scriptsize Transf.}};
            \node[sbox] (gs) at (4.75,1.93) {\shortstack[c]{\small\(\widehat L(X)\)\\[-2.5pt]\scriptsize Scalar Score}};
            \draw[flow,gray!70] (go.east) -- node[above=1pt,font=\fontsize{6.2}{6.5}\selectfont,text=gray!70!black] {\(\sigma\) Collapsed} (gs.west);
            \draw[scalarfeedback] (gs.south) -- (4.75,1.46) -- (0.75,1.46) -- (go.south);
            \node[font=\fontsize{5.9}{6.2}\selectfont,text=gray!70!black] at (2.75,1.34) {Scalar Feedback};

            \node[font=\bfseries\fontsize{6.5}{7}\selectfont,anchor=west] at (0.14,1.06) {Coupled Optimization};
            \node[cbox] (no) at (0.75,0.58) {\shortstack[c]{\small\(X\)\\[-2.5pt]\scriptsize Transf.}};
            \node[xboxnpu] (ne) at (2.45,0.58) {\shortstack[c]{\small\(\sigma\)\\[-2.5pt]\scriptsize Schedule}};
            \node[sbox] (ns) at (4.75,0.58) {\shortstack[c]{\small\((\widehat L,b)\)\\[-2.5pt]\scriptsize Model Output}};
            \draw[flow,violet!75!black] (no.east) -- (ne.west);
            \draw[flow,orange!85!black] (ne.east) -- (ns.west);
            \draw[feedback] (ns.south) -- (4.75,0.02) -- (2.85,0.02) -- (2.85,0.31);
            \draw[feedback] (2.05,0.31) -- (2.05,0.02) -- (0.75,0.02) -- (no.south);
            \node[font=\bfseries\fontsize{5.8}{6.1}\selectfont,text=green!45!black] at (3.90,-0.14) {Analyze};
            \node[font=\bfseries\fontsize{5.8}{6.1}\selectfont,text=green!45!black] at (1.45,-0.14) {Update \(X\)};
        \end{tikzpicture}%
        }
        \vspace{-0.03in}
        {\footnotesize (d) Feedback interfaces.\par}
    \end{minipage}
    \caption{Evidence for transformation--scheduling coupling. (a) The same attention pipeline on H100 and Trainium~2 under progressively deeper software-controlled overlap; latency is normalized per platform and activity is interpreted within platform. (b) ANOVA decomposition of transformations, scheduling, and their interaction. (c) Spearman ranking score between modeled and measured transformation orderings. (d) Aggregate scoring collapses kernel schedule \(\sigma\) into one scalar; composable modeling retains \(\sigma\) and attributed bottleneck state \(b\) to update \(X\).}
    \vspace{-0.08in}
    \label{fig:positioning_evidence}
\end{figure*}

Figure~\ref{fig:positioning_evidence}(d) makes the interface gap concrete. Transformation systems search tiling, fusion, layout, loop order, and mapping, but typically evaluate candidates through measured, learned, or analytical scalars~\cite{halide,tvm,tensorir,ansor,autotvm,tiramisu,triton,roller,timeloop,maestro,tileflow,Welder}. Twill and Tawa address explicit GPU scheduling~\cite{twill,tawa}; STEP targets the stronger transformation--scheduling coupling observed under the software-managed NPU contract. Figure~\ref{fig:positioning_evidence}(c) shows the consequence: aggregate models lose ranking fidelity because they omit fine-grained multi-engine ordering and time-varying scratchpad liveness. \textbf{What is missing is a schedule-explicit compiler loop that optimizes each transformation's multi-engine schedule, composes its performance and resource state, and accurately maps limiting operations and buffers back to the transformation choices that should change.}

We present \textbf{STEP}, a framework that couples program transformation and kernel scheduling on multi-engine NPUs. For each transformation configuration, STEP lowers a directed acyclic graph (DAG) of DMA and compute operations, synthesizes a legal multi-engine schedule, and evaluates it with the composable performance model. The model derives latency, engine utilization, DMA serialization, and live-buffer pressure while retaining operation/buffer provenance. It preserves candidate rankings while evaluating candidates \(859\times\) faster than profiling on geometric mean. Bottleneck analysis maps limiting objects to targeted transformation updates before rescheduling. A backend emits only the selected transformed kernel and schedule as NKI or Pallas code; search candidates are not compiled and executed individually. \textbf{STEP closes the loop by inserting composable schedule modeling between transformation and update: transformations instantiate the scheduling problem, and attributed schedule state steers the next transformation.}

We implement STEP with a shared optimization core across AWS Trainium~2 and Google TPU~v5e/v6e. Each platform contributes a compact performance-and-constraints table and platform-specific primitive semantics and mappings. STEP improves over vendor compilers by 2.1\(\times\), 1.4\(\times\), and 1.3\(\times\) geomean across the three platforms, outperforms NKI-ported academic baselines by up to 2.5\(\times\), improves over fixed-transformation scheduling by 1.3\(\times\), and improves full-model Qwen-8B TTFT and decode throughput by up to 2.3\(\times\) and 1.8\(\times\), respectively. \textbf{STEP is open-sourced.}\footnote{\url{https://github.com/Yufan-Du/HPCA27-STEP}}

\begin{list}{\labelitemi}{%
    \setlength{\leftmargin}{0.65em}%
    \setlength{\labelwidth}{0.50em}%
    \setlength{\labelsep}{0.15em}%
    \setlength{\itemindent}{0pt}%
    \setlength{\listparindent}{0pt}%
    \setlength{\parsep}{0pt}%
    \setlength{\topsep}{3pt}%
    \setlength{\itemsep}{1pt}%
}
    \item \textbf{We quantify transformation--scheduling coupling}: scheduling is first-order and transformation rankings are schedule-dependent.
    \item \textbf{We build a schedule-explicit composable model} of multi-engine ordering and time-varying scratchpad liveness from characterized operations.
    \item \textbf{We close the loop with attributed feedback}, mapping limiting operations and buffers to stage-local transformation choices.
    \item \textbf{We validate STEP across three production NPUs}, outperforming vendor compilers by 2.1\(\times\), 1.4\(\times\), and 1.3\(\times\) geomean on Trainium~2, TPU~v5e, and TPU~v6e, and improving full-model Qwen-8B TTFT/decode throughput by up to 2.3\(\times\)/1.8\(\times\).
\end{list}

\section{Why Transformation and Scheduling Must Be Considered Together}
\label{sec:positioning}

We first measure how strongly scheduling affects performance and whether its best choice depends on transformation, then introduce the model that makes this joint space searchable (Figure~\ref{fig:positioning_evidence}).

\subsection{Kernel Scheduling Is First-Order on NPUs}

To isolate scheduling, we fix the attention algorithm and all transformations. Figure~\ref{fig:positioning_evidence}(a) varies only schedule degree: 1 is the least-overlapped legal schedule; 2--4 progressively deepen cross-tile pipelining and compute--movement overlap.

These schedules span \(3.3\times\) in latency and 30--90\% Vector Engine activity on Trainium~2, versus \(1.3\times\) and about 40\% compute activity on H100. GPU caches, dynamic warp issue, and arbitration mediate static pipelines~\cite{cuda-programming-guide}; explicit NPU dependencies and data movement leave more scheduling responsibility to software.

\subsection{Transformations and Scheduling Are Strongly Coupled}

Sensitivity alone does not establish that transformation and scheduling interact, so we use two-way ANOVA to separate their main effects. Figure~\ref{fig:positioning_evidence}(b) shows substantially greater interaction on Trainium~2 than H100. This matches the NPU contract: transformations alter operations, dependencies, buffer lifetimes, and feasible schedules, so their rankings depend on the selected schedule.

\begin{figure}[t]
    \centering
    \includegraphics[width=0.95\columnwidth]{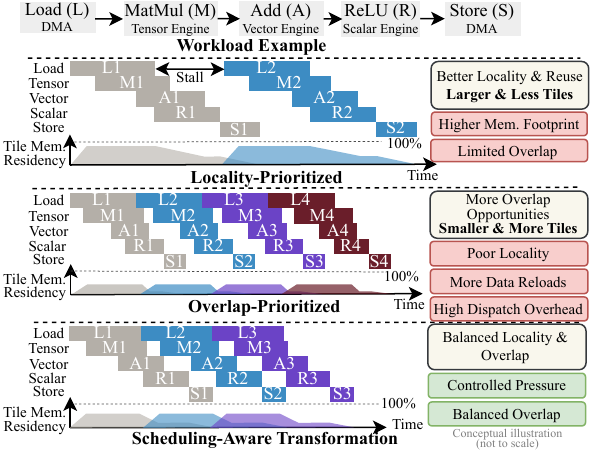}
    \vspace{-0.1in}
    \caption{Program-transformation/kernel-scheduling coupling. Coarser tiles improve locality but raise per-tile residency and restrict overlap; finer tiles expose overlap but add movement and dispatch. STEP balances both under scratchpad capacity.}
    \vspace{-0.10in}
    \label{fig:organization_induced_execution}
\end{figure}

Larger memory tiles improve reuse and primitive efficiency but raise scratchpad residency, limiting in-flight tiles; finer tiles expose more work but add DMA, dispatch, and rematerialization. Thus, transformations define the schedule space, while the selected schedule determines engine use (Section~\ref{sec:execution_objective}).

\subsection{Explicit NPU Execution Enables Composable Modeling}

Joint search must evaluate many transformation--schedule pairs. Profiling each requires compilation and execution, while aggregate scores discard schedule and resource state. Software-managed NPUs expose operations, dependencies, engine assignments, and buffer lifetimes, enabling schedule-aware cost composition.

STEP composes primitive costs under precedence, engine-exclusivity, and capacity constraints to return full-kernel latency, engine-utilization timelines, logical scratchpad residency, and attributed bottleneck state (Section~\ref{sec:problem_setting}). It does not execute tensor values or reproduce every hidden microarchitectural cycle.

Figure~\ref{fig:positioning_evidence}(d) contrasts GPU search, where hardware arbitration can make aggregate scores useful. On NPUs, discarding \(\sigma\) omits a critical variable. In Figure~\ref{fig:positioning_evidence}(c), adapted Ansor/AutoTVM, Roofline, and LLMCompass models rank less accurately: LLMCompass reaches 0.67 on attention, versus STEP's 0.97 and near-perfect correlation across all three workloads. Although LLMCompass models tiling, mapping, and double buffering, it does not compose arbitrary multi-engine ordering with time-varying scratchpad liveness. This motivates evaluating candidates with optimized schedules and retaining resource-specific explanations.

Explicit execution creates the optimization difficulty but also makes it tractable. \textbf{Composable modeling removes device execution from the search inner loop while returning resource-specific causes for the next transformation.}

\section{Problem Setting and Formulation}
\label{sec:problem_setting}

We now define the objects used throughout STEP. The hardware contract determines what the compiler controls; a transformation instantiates an operation DAG and its buffers; a schedule chooses a legal execution of that DAG. This formulation makes precise why transformation and scheduling form one optimization problem.

\subsection{Software-Managed Multi-Engine Contract}
\label{sec:arch_model}

\begin{figure}[!t]
    \centering
    \resizebox{0.75\columnwidth}{!}{%
        \includegraphics[width=\columnwidth]{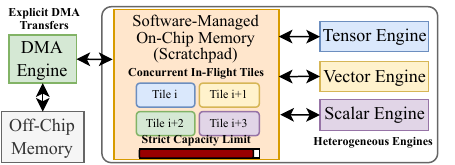}
    }
    \vspace{-0.07in}
    \caption{Software-managed NPU contract: explicit data movement, scratchpad placement, heterogeneous engines, and compiler-controlled ordering.}
    \vspace{-0.12in}
    \label{fig:arch_model}
\end{figure}

Google TPU, AWS Trainium, Qualcomm Cloud AI~100, and Huawei Ascend differ in primitive shape and hierarchy but share tensor/vector/scalar engines, explicit DMA, and software-managed scratchpad~\cite{google-tpu-v4-docs,google-tpu-system-arch,aws-neuroncore-v3,aws-trainium-nki-arch,qualcomm-cloud-ai100-arch,huawei-ascend-arch}. As Figure~\ref{fig:arch_model} shows, software places intermediates in compiler-visible memory and orders heterogeneous-engine work.

Because software chooses scratchpad placement, engine mapping, dependencies, and overlap, transformations change the scheduling problem itself. STEP targets the custom-kernel layer: a transformation instantiates DMA/compute operations and buffers, and a schedule selects their legal order and overlap. Hardware executes only the selected kernel; candidate evaluation is performed by the model described next.

\subsection{Program Transformations as Physical Decisions}
\label{sec:organization_space}

\begin{figure}[t]
    \centering
    \includegraphics[width=0.82\linewidth]{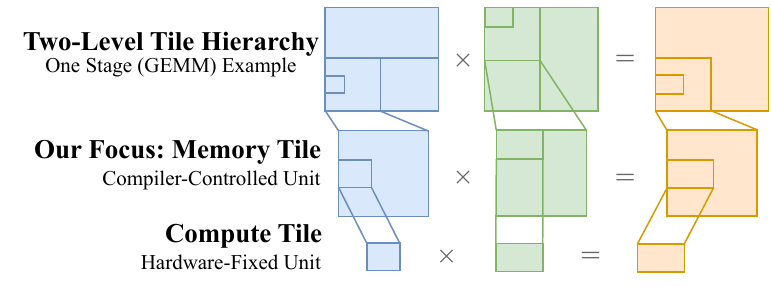}
    \vspace{-0.10in}
    \caption{Two-level tile hierarchy. Compute tiles match hardware primitive shapes; memory tiles define DMA units, scratchpad buffers, and producer--consumer tile instances.}
    \vspace{-0.12in}
    \label{fig:tile_hierarchy}
\end{figure}

Transformations preserve semantics but change the physical operations and buffers seen by scheduling. Figure~\ref{fig:tile_hierarchy} distinguishes two tile levels.

Compute tiles match hardware primitives; compiler-selected memory tiles group them into DMA transfers and scratchpad allocations, setting transfer/buffer size, reuse, and operation granularity.

Given a fused operator skeleton \(P\) with stages \(i=1,\ldots,n\), STEP represents the transformation space as
\[
X=\{x_i\}_{i=1}^{n},\qquad x_i=(g_i,p_i,h_i,m_i),
\]
where \(g_i\) is memory-tile shape, \(p_i\) is loop order, \(h_i\) is operand hoisting, and \(m_i\) is engine mapping. Producer--consumer alignment is induced by the loop orders chosen for adjacent stages rather than represented as a separate field.

We choose these four transformation dimensions because they govern the execution decisions that matter on a software-managed multi-engine NPU: tile shape sets operation granularity and locality; loop order and operand hoisting determine data reuse and buffer lifetimes; and engine mapping assigns work to tensor, vector, and scalar engines. Scheduling then determines when this transformed work runs and overlaps with DMA. Together, these dimensions provide a focused search space spanning the principal spatial choices that interact with NPU scheduling. The 240 independently generated kernels in Section~\ref{sec:model_accuracy} provide a broader test of this coverage beyond our ten evaluation workloads: the common operation-level representation achieves 0.97 latency-ranking correlation with hardware and identifies the bottleneck in 233 of 240 cases. These results support the four dimensions as a practical execution-level space for diverse kernels expressed through compute, DMA, and synchronization primitives. STEP optimizes how a supplied computation runs; algorithm changes and fusion discovery can supply new computations to this shared execution-level search.

\begin{figure}[t]
    \centering
    \includegraphics[width=0.98\columnwidth]{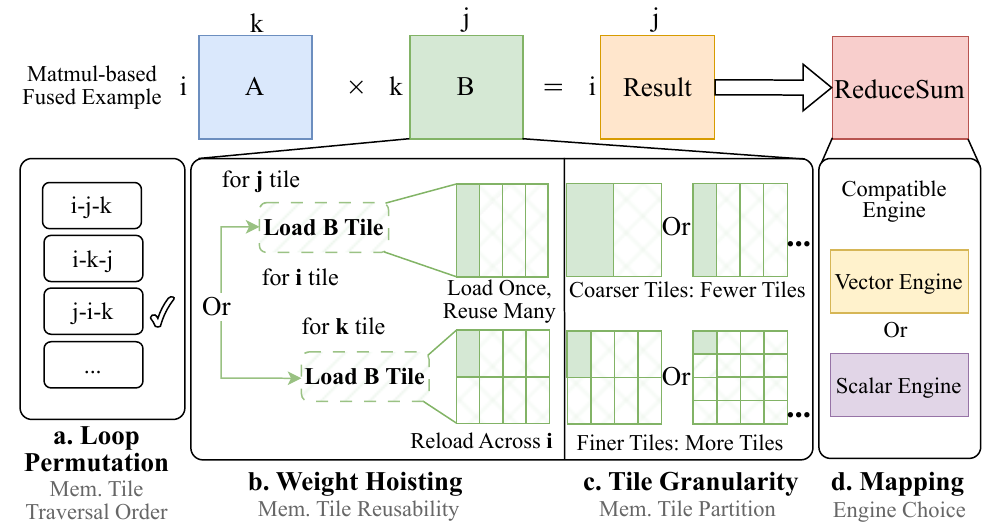}
    \vspace{-0.10in}
    \caption{Program-transformation space for a matmul-based stage: loop permutation changes traversal; hoisting moves reusable loads outside an inner tile loop; memory-tile shape changes operation granularity; and mapping selects a compatible engine.}
    \vspace{-0.10in}
    \label{fig:transformation_space}
\end{figure}

Figure~\ref{fig:transformation_space} illustrates one stage. Loop order \(p_i\) controls tile production order. Hoisting \(h_i\) keeps a reusable load or producer result across inner-loop iterations, e.g., one \(B\) tile across multiple \(i\) tiles. Tile shape \(g_i\) trades reuse against schedulable granularity, while mapping \(m_i\) changes engine contention. The mathematics is unchanged, but scheduling sees different operations and buffers.

Fusion couples stages through producer/consumer loop alignment.

\begin{figure}[t]
    \centering
    \includegraphics[width=0.82\columnwidth]{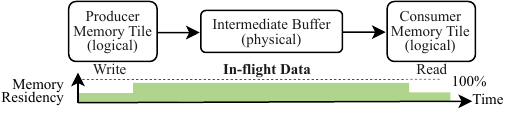}
    \vspace{-0.10in}
    \caption{Each intermediate tile buffer is live from its producer write to its final read; program transformations determine which buffers coexist.}
    \vspace{-0.12in}
    \label{fig:instance_buffer}
\end{figure}

As Figure~\ref{fig:instance_buffer} shows, aligned loop orders enable early consumption and reuse; misalignment increases buffer coexistence, while hoisting extends selected lifetimes. Scratchpad pressure therefore depends on both transformation and schedule.

\subsection{Transformation-Induced Kernel DAG and Schedule}
\label{sec:event_instance}

The transformation tuple \(X\) specifies physical choices, not execution order. Lowering materializes \(X\) as a kernel operation DAG; scheduling then selects legal order and overlap:
\[
G_X=L(P,X)=(V_X,A_X,B_X),
\]
where \(V_X\) contains DMA, tensor, vector, scalar, and synchronization operations; \(A_X\) contains intra-stage, producer--consumer, cross-tile, and required-order dependencies; and \(B_X\) contains scratchpad buffers with their size, producer, consumers, and reuse scope. Each operation records its tile coordinate, assigned engine, operands, and pre-characterized cost.

A kernel schedule \(\sigma\in\Sigma(G_X)\) assigns operation order and overlap while respecting dependencies, engine exclusivity, and scratchpad capacity. A compact performance-and-constraints table \(H\) supplies the entries composed by the shared model:
\[
M_H(G_X,\sigma)
=\bigl(\widehat L_H(X,\sigma),\{U_k(t)\},R(t),b\bigr),
\]
where \(\widehat L_H\) is full-kernel latency, \(U_k(t)\) is engine utilization, \(R(t)\) is scratchpad residency, and \(b\) is attributed bottleneck state. The model evaluates compiler-visible operations and buffers; it does not execute tensor values.

\begin{table}[t]
\centering
\small
\caption{Performance-and-constraints table for composable modeling.}
\vspace{-0.04in}
\label{tab:platform_model}
\setlength{\tabcolsep}{3pt}
\renewcommand{\arraystretch}{1.06}
\resizebox{\columnwidth}{!}{%
\begin{tabular}{p{0.20\columnwidth} p{0.37\columnwidth} p{0.37\columnwidth}}
\toprule
\textbf{Component} & \textbf{Pre-characterized entry} & \textbf{Composed state} \\
\midrule
Compute operation & Primitive shape, datatype, engine affinity, cost & Tensor/vector/scalar engine timelines \\
DMA operation & Source/destination, transfer size, latency/bandwidth & DMA timing and uncovered movement \\
Scratchpad buffer & Size, producer write, consumer reads, reuse scope & Time-varying residency and capacity \\
Constraints & Legal shapes and mappings, engine and memory limits & Feasible schedules and bottleneck attribution \\
\bottomrule
\end{tabular}%
}
\vspace{-0.08in}
\end{table}

Table~\ref{tab:platform_model} separates one-time characterization from per-candidate composition. Vendor constraints and primitive calibration supply legal shapes, affinities, capacities, and costs; STEP composes them using each candidate's DAG, schedule, and buffer lifetimes.

Transformations compute the same \(P\) but create different scheduling problems. Coarser tiles form fewer, longer operations and larger buffers; finer tiles expose more operations and earlier releases. Loop order, hoisting, and mapping alter dependencies, coexistence, and engine contention. Thus \(G_{X_1}\neq G_{X_2}\) and generally \(\Sigma(G_{X_1})\neq\Sigma(G_{X_2})\).

\begin{figure}[t]
    \centering
    \begin{minipage}[t]{0.48\columnwidth}
        \centering
        \includegraphics[width=\linewidth]{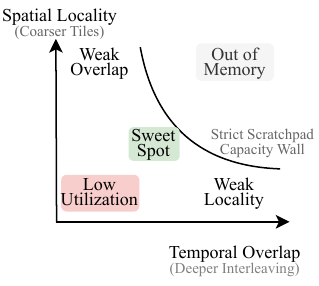}
        \vspace{-0.08in}
        {\footnotesize (a) Conceptual schedule space.\par}
    \end{minipage}
    \hfill
    \begin{minipage}[t]{0.48\columnwidth}
        \centering
        \includegraphics[width=\linewidth]{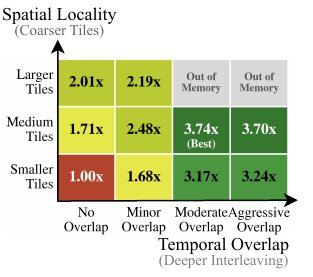}
        \vspace{-0.08in}
        {\footnotesize (b) Trainium~2 measurement.\par}
    \end{minipage}
    \vspace{0.02in}
    \caption{Program transformations change the feasible kernel-schedule set. Coarser tiles improve locality but eliminate schedules that exceed scratchpad capacity; finer tiles admit deeper overlap at weaker locality. The measured optimum is interior.}
    \vspace{-0.08in}
    \label{fig:organization_plan_sets}
\end{figure}

The measured landscape confirms that changing \(X\) changes schedule feasibility as well as latency.

\begin{figure}[t]
    \centering
    \includegraphics[width=0.97\columnwidth]{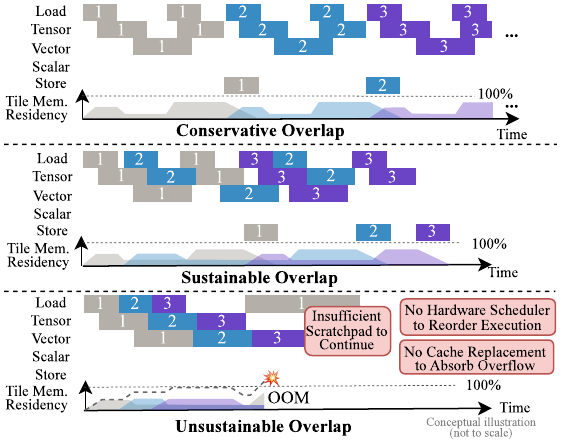}
    \vspace{-0.10in}
    \caption{Kernel schedules for a fixed transformation. Conservative schedules underutilize engines; sustainable overlap uses available concurrency; overly aggressive schedules exceed scratchpad capacity.}
    \vspace{-0.09in}
    \label{fig:temporal_design_space}
\end{figure}

For fixed \(X\), scheduling seeks sustainable overlap within this feasible range.

\subsection{Coupled Optimization Objective}
\label{sec:execution_objective}

Here \(X\) determines \(G_X\) and its feasible schedules, while \(\sigma\) selects within that set. STEP solves
\[
\min_{X,\sigma}\;\widehat L_H(X,\sigma)
\quad\text{s.t.}\quad
\sigma\in\Sigma(G_X).
\]
STEP alternates proposing \(X\), optimizing its schedule, analyzing the result, and updating \(X\). Transformations set granularity, locality, mapping, and lifetimes; schedules set timing, overlap, and feasibility. A shared lowered representation evaluates both; hardware is reserved for final measurement and validation.

\section{STEP Overview}
\label{sec:step_overview}

Each candidate follows four steps: lower transformation \(X\) of program skeleton \(P\) into DAG \(G_X\), find a legal schedule \(\sigma\), model latency and bottleneck state \(b\), and use \(b\) to propose \(X'\):
\[
X\rightarrow G_X\xrightarrow{\text{schedule}}\sigma
\xrightarrow{M_H}(\widehat L,b)\rightarrow X'.
\]
Transformations define operations, buffers, and feasible schedules; attribution links bottlenecks to choices for the next update.

\begin{figure}[t]
    \centering
    \includegraphics[width=\columnwidth]{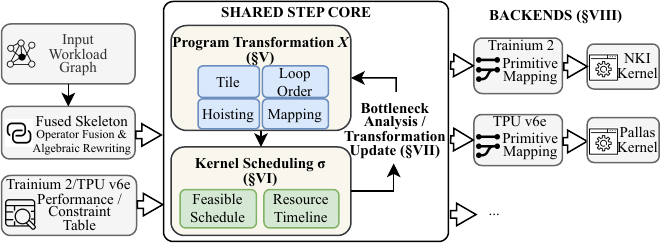}
    \vspace{-0.12in}
    \caption{STEP architecture. A shared core searches program transformations, optimizes kernel schedules, composes performance from table entries, and uses attributed bottlenecks for transformation updates. Thin backends emit the selected transformed kernel and schedule.}
    \vspace{-0.08in}
    \label{fig:step_overview}
\end{figure}

The performance-and-constraints table in Figure~\ref{fig:step_overview} records legal primitive shapes and engine affinities, scratchpad and accumulator capacities, per-engine costs, and DMA bandwidth/latency. The shared core lowers each transformation into operations and buffer lifetimes, schedules a feasible window, and composes full-kernel latency and resource curves. Critical engines, serialized DMA, peak buffers, and fragmentation remain linked to their originating transformation fields.

Trainium and TPU share this core; only the compact platform table and primitive semantics/mappings change. \textbf{Search, scheduling, modeling, and attribution remain shared.} Hardware measures final kernels and validates the model, not every candidate.

\section{Program Transformation Search}
\label{sec:upper_level}

\label{sec:spatial_candidate}

For each workload, STEP searches bounded, stage-local tile shapes, loop orders, operand hoisting, and engine mappings (Section~\ref{sec:organization_space}).
Choices vary by stage: matmul supports multiple memory tiles and \(i/j/k\) orders; elementwise operators allow fewer orders; reductions may map to vector or scalar engines. Hoisting retains operands across iterations; each choice changes operation costs, dependencies, buffer lifetimes, and contention.

\subsection{Hardware-Aligned Initialization}
\label{sec:spatial_init}

The product space is too large to enumerate, so STEP initializes physically plausible configurations. Memory tiles respect primitives, scratchpad layout, DMA, and engine compatibility~\cite{roller,akg}; producer/consumer orders favor less materialization and shorter lifetimes; mappings follow platform affinities while retaining alternatives for reductions and narrow work. Initialization filters candidates that cannot lower legally without fixing the final choice.

\subsection{Model-Guided Exploration}
\label{sec:spatial_search}

STEP maintains a bounded candidate pool; each candidate is lowered, scheduled, and modeled. Beyond a scalar cost, the model identifies peak-residency buffers, serialized critical-path DMA, overloaded engines, and stages fragmented into short operations.

For selected candidates, STEP updates only transformation dimensions implicated by this bottleneck analysis, while retaining limited random mutations for diversity. It responds to scratchpad pressure by reducing tile shape or undoing operand hoisting, to critical DMA by changing loop order or increasing reuse, to engine imbalance by changing mapping, and to excessive operation count by coarsening the implicated stage. Lowering each update creates a new operation DAG and scheduling problem. This feedback exploits the explicit NPU execution contract; Twill and Tawa address GPU scheduling under a different, hardware-mediated contract~\cite{twill,tawa}.

\section{Kernel Scheduling and Composable Performance Modeling}
\label{sec:lower_level}

For a candidate transformation, lowering produces a kernel DAG \(G_X=(V_X,A_X,B_X)\). This section explains how STEP first finds a legal, low-latency schedule for that DAG, then composes the recurring schedule into a full-kernel estimate. Because the schedule and estimate share operation, dependency, engine, and buffer state, their output includes both latency and its resource-level causes.

\subsection{Kernel Scheduling Formulation}
\label{sec:temporal_problem}

For a fixed transformed DAG, each operation \(v\in V_X\) has assigned engine \(k(v)\), modeled duration \(\ell_v\), start time \(s_v\), and execution interval \(I_v=[s_v,s_v+\ell_v)\). STEP minimizes makespan \(T\):
\[
\min T,\qquad T\ge s_v+\ell_v\quad\forall v\in V_X,
\]
subject to three classes of constraints. First, every dependency must be respected:
\[
s_v\ge s_u+\ell_u,\qquad \forall (u,v)\in A_X.
\]
Second, operations assigned to the same tensor, vector, scalar, or DMA engine cannot overlap:
\[
I_u\cap I_v=\varnothing,\qquad k(u)=k(v).
\]
Third, scratchpad usage cannot exceed capacity. For buffer \(b\), let \(p(b)\) be its producer and \(r_b\) the completion time of its final consumer. Then
\[
R(t)=\sum_{b:\,s_{p(b)}\le t<r_b}\operatorname{size}(b)
\le C_{\mathrm{spad}}\qquad\forall t.
\]

STEP encodes dependencies, exclusive engine/DMA usage, and
scratchpad capacity as hard CP-SAT constraints~\cite{cp_sat},
guaranteeing legality under our shared multi-engine NPU abstraction.
Target-specific restrictions, such as additional synchronization
requirements, are incorporated through backend-specific constraints.
We focus on the common scheduling principles while accommodating
hardware-specific execution rules.

\subsection{Platform Characterization and Cost Composition}
\label{sec:model_construction}

STEP exploits two properties of multi-engine NPUs to enable
compact and reusable cost characterization. First, strict ISA constraints
restrict legal instruction shapes, layouts, and data transfers, making
primitive costs regular and predictable. Second, explicit software control
over execution and data movement limits dynamic hardware interference.
Together, these properties allow STEP to model primitive costs with
simple functions and compose them according to an explicit schedule,
rather than profiling complete kernels.

To support a new NPU without changing STEP's shared optimizer, we
construct a platform table $H$ containing legal primitive configurations,
engine/DMA mappings, memory capacities, synchronization requirements,
and calibrated costs.

For each supported ISA/DMA primitive family, we measure 2--4
legal shapes or transfer sizes and fit a cost model consisting of
a fixed overhead and a shape- or transfer-size-linear term.
On Trainium~2, 151 microbenchmarks cover the supported families,
including BF16 and FP32 where applicable, in just 8 minutes.

Unmeasured shapes within the supported configurations are
estimated using these fitted models. When an operation is lowered
into multiple primitive tiles, their costs are composed accordingly.
Every emitted primitive must have a supported shape, layout, dtype,
memory path, and cost entry; new primitives or execution regimes
require extending $H$ with additional characterization.

Calibration uses only primitive microbenchmarks, with no
workload, candidate DAG, or schedule information. Once constructed,
$H$ is frozen: STEP performs no test-time fitting, recalibration,
or hardware queries. Evaluation candidates and independently
generated validation kernels are held out from calibration;
full-kernel prediction accuracy is evaluated in
Section~\ref{sec:model_accuracy}.

For each candidate, STEP schedules $G_X$ and composes the calibrated
costs from $H$. Operations occupy their assigned engines for modeled
durations, while dependencies, permitted DMA-compute overlap, and
buffer lifetimes determine the resulting latency and scratchpad
pressure. Thus, kernels with identical primitive costs can exhibit
different performance depending on their scheduling and resource
contention.

\subsection{Reduced-Window Scheduling and Full-Kernel Composition}
\label{sec:temporal_eval}

Many mainstream ML kernels divide large tensors into tiles and apply the same ordered operator stages to each tile. For interior tiles, both the stage sequence and the fixed-distance producer--consumer dependencies therefore repeat; only the finite pipeline fill/drain and any partial boundary tiles differ. This structure creates an opportunity for temporal modeling: a full tile graph repeats operation intervals and resource/buffer constraints across many tiles, whereas a short window can capture the recurring schedule, including its alternating logical-buffer phases.

Scheduling the full graph can be costly as tile count and fused-stage count grow. In five representative kernels, the evaluation spans 32--256 tiles and 7--18 stages; full-kernel CP-SAT takes 0.03--60.2\,s, compared with 0.007--0.021\,s for the reduced windows (Table~\ref{tab:cp_efficiency}).

\begin{figure*}[t]
    \centering
    \includegraphics[width=0.92\textwidth]{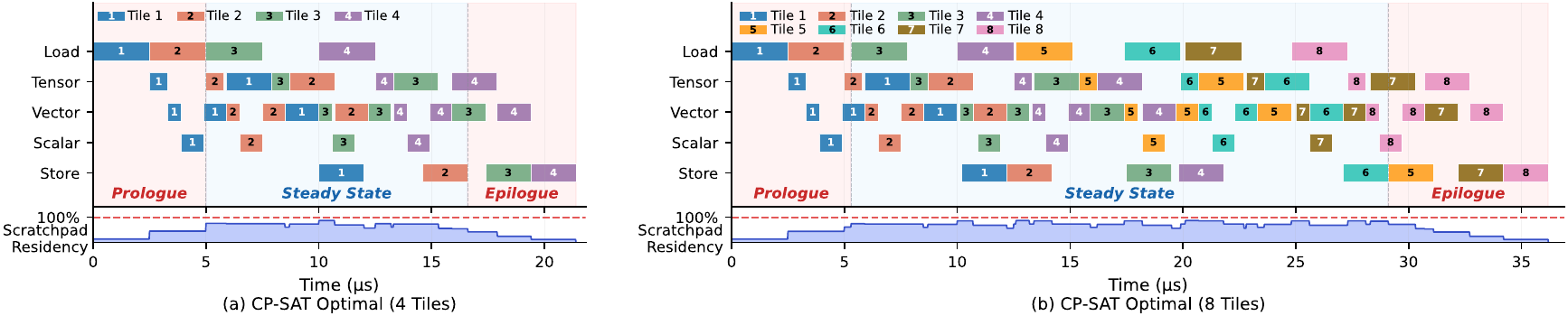}
    \vspace{-0.1in}
    \caption{Repeated tile pipelines motivate reduced-window scheduling: STEP preserves the finite prologue/epilogue and recurring engine/buffer pattern, then composes the remaining tile iterations.}
    \vspace{-0.02in}
    \label{fig:cp_extrap}
\end{figure*}

Figure~\ref{fig:cp_extrap} shows the reduced window within the full tile pipeline. STEP schedules consecutive tile iterations while retaining their stage order, fixed-distance dependencies, and buffer phase. It enlarges the window until the critical engine, per-iteration makespan, logical-buffer phase, and peak residency stabilize; the smallest window meeting these tests is \(H^\ast\).

Let \(T(H^\ast)\) be the scheduled time for the stable window. If its recurring portion processes \(N_{\mathrm{ss}}\) tile iterations in time \(T_{\mathrm{ss}}\), the amortized cost per additional tile is \(\Delta_{\mathrm{ss}}=T_{\mathrm{ss}}/N_{\mathrm{ss}}\). For a kernel with \(N\) tile iterations, STEP estimates
\[
\widehat L(N)=T(H^\ast)+(N-H^\ast)\Delta_{\mathrm{ss}}.
\]
Thus the solved window accounts for finite pipeline behavior, while the measured recurring schedule is composed over the remaining tiles to estimate latency, engine utilization, and scratchpad residency.

Reduced-window composition is justified only when the tile-stage pattern repeats and the window metrics stabilize. For a workload without that recurring structure, the reduced window cannot represent the full schedule; its full tile graph must be scheduled instead. On the five evaluated kernels, the reduced-window estimates are within 0--1.1\% of full-solve latency (Table~\ref{tab:cp_efficiency}).

\subsection{Modeled Performance and Bottleneck State}
\label{sec:temporal_outputs}

The optimized schedule and full-kernel composition return the latency, engine timelines, residency, and bottleneck state defined in Section~\ref{sec:problem_setting}.
State \(b\) records sustainable overlap, critical DMA/engine operations, peak-live buffers, and fragmented stages. Operation/buffer provenance attributes each bottleneck to tile shape, loop order, hoisting, or mapping. Hardware characterizes costs and validates alignment; search uses model evaluation rather than executing each candidate.

\section{Attributed Feedback for Transformation Search}
\label{sec:temporal_diag}

Exhaustively scheduling every legal transformation would take days (Section~\ref{sec:staged}), but each CP-SAT solve exposes critical engine work, transfers with little overlap, peak-live buffers, and their originating stages. STEP uses this provenance to target stage-local updates, reducing candidate evaluations while retaining schedule-aware assessment.

Explicit engines, data movement, regular instruction families, and recurring tiles make NPU diagnoses actionable. STEP distills repeated experiments and engineering experience into extensible rules mapping schedule evidence to transformation updates; platform- or workload-specific rules can be added without changing attribution or scheduling.

\begin{table}[t]
\centering
\small
\caption{Examples of feedback rules linking schedule evidence to targeted transformation updates.}
\vspace{-0.04in}
\label{tab:bottleneck_updates}
\setlength{\tabcolsep}{3pt}
\renewcommand{\arraystretch}{1.06}
\resizebox{\columnwidth}{!}{%
\begin{tabular}{p{0.27\columnwidth} p{0.34\columnwidth} p{0.33\columnwidth}}
\toprule
\textbf{Bottleneck} & \textbf{Schedule evidence} & \textbf{Candidate update} \\
\midrule
Scratchpad peak & Buffers live at peak residency & Shrink implicated tile dimensions or undo hoisting that extends their lifetimes \\
Critical-path DMA & Transfers with little compute overlap & Increase operand reuse through hoisting or loop-order changes \\
Engine saturation & Critical operations on a busy engine & Remap compatible stages or change traversal \\
Fragmented work & Many short operations in one stage & Coarsen that stage's work \\
Limited tile concurrency & Long-lived buffers prevent another tile from starting & Change tile shape, loop order, or hoisting to shorten residency \\
\bottomrule
\end{tabular}%
}
\vspace{-0.08in}
\end{table}

At each round, the schedule cues focus edits on the associated tile, loop, hoisting, or mapping fields. STEP lowers and reschedules the updated kernel, so the next diagnosis reflects the effects of that change.

The diagnosis identifies the resource whose modeled service rate most affects latency: accelerating it by 10\% reduces latency by 7.4--8.9\%, compared with at most 0.9\% for other resources (Section~\ref{sec:resource_sensitivity}). This sensitivity supports using attribution to prioritize transformation updates. Attribution links each bottleneck to responsible stages and transformation fields; STEP lowers each rule-guided update and recomputes movement, synchronization, and residency with the same schedule model before comparing candidates.

\subsection{Examples of Attributed Feedback}
\label{sec:attributed_feedback_examples}

\begin{figure*}[!b]
    \centering
    \includegraphics[width=\textwidth]{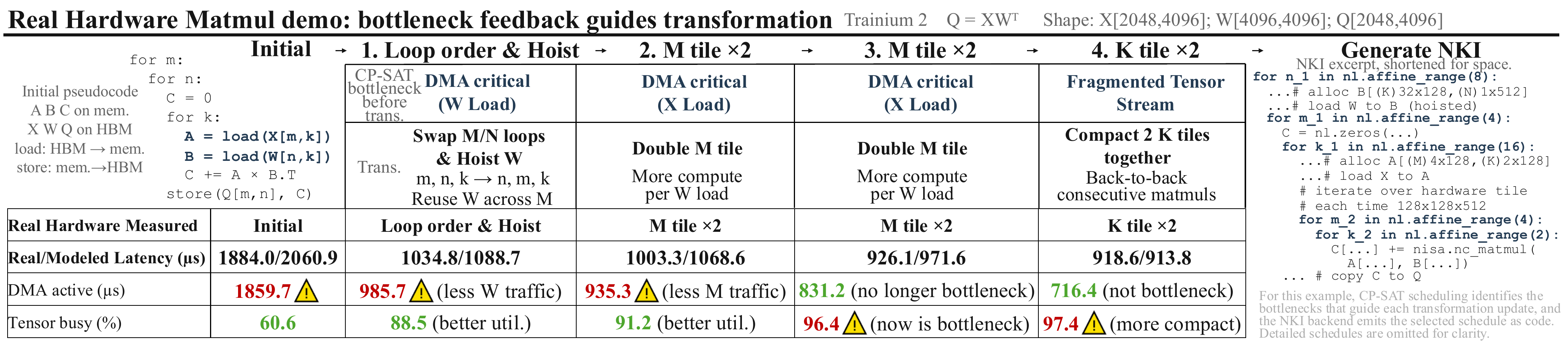}
    \vspace{-0.08in}
    \caption{{End-to-end feedback for a Trainium~2 matrix multiplication, connecting diagnosed bottlenecks, rule-guided transformations, measured engine behavior, and the resulting NKI code.}}
    \vspace{-0.06in}
    \label{fig:simple_demo}
\end{figure*}

Figure~\ref{fig:simple_demo} applies the same loop to a Trainium~2 matrix multiplication. Each round re-diagnoses the rescheduled kernel: W-load and then X-load DMA bottlenecks drive loop reordering, W hoisting, and larger M tiles; once the Tensor engine becomes critical, the update instead compacts its fragmented stream by grouping K tiles. Because the bottleneck moves with each change, STEP diagnoses after every update rather than scoring candidates once. Section~\ref{sec:matmul_case} quantifies each step on hardware.

\begin{figure}[t]
    \centering
    \includegraphics[width=0.72\columnwidth]{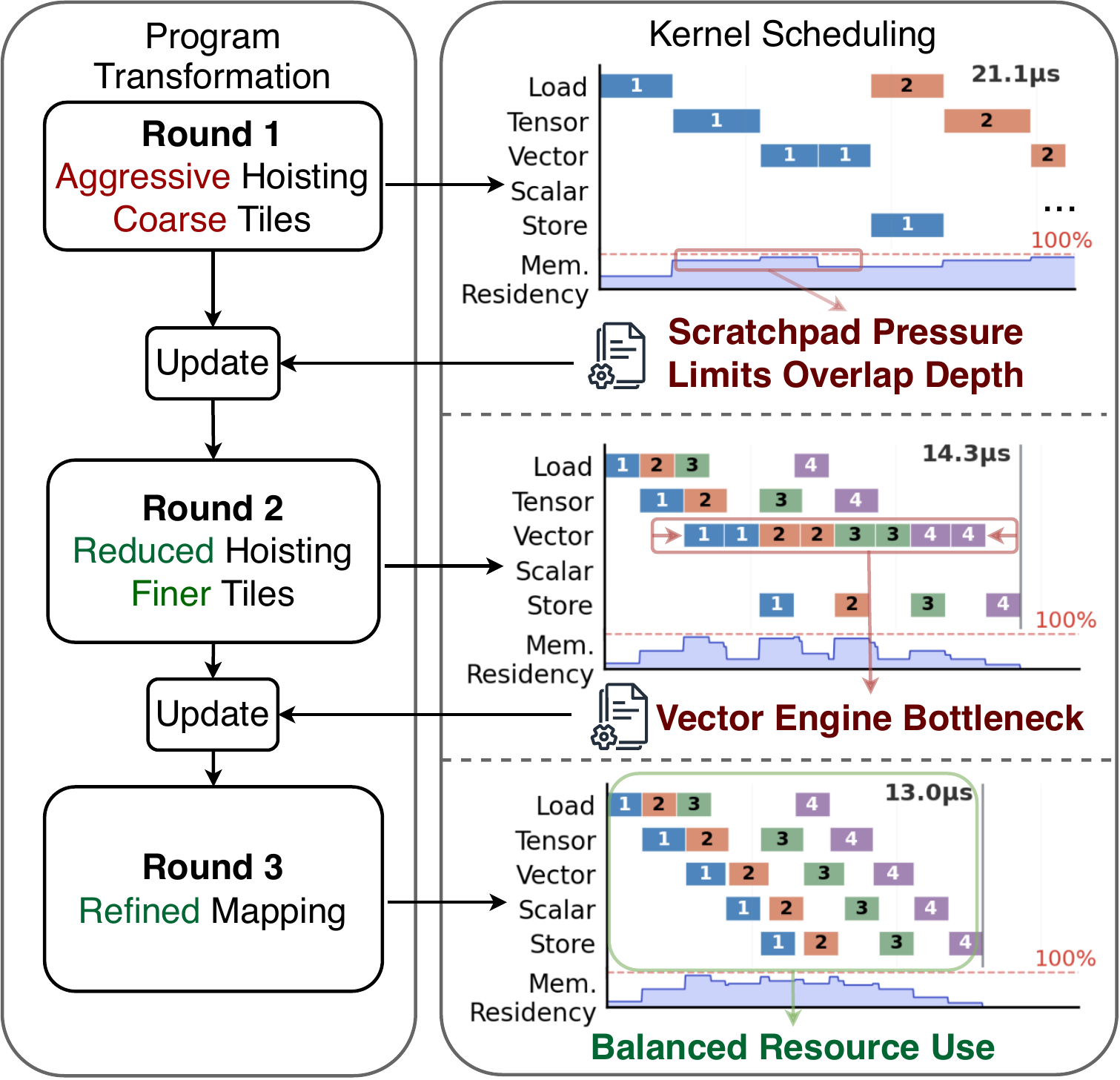}
    \vspace{-0.10in}
    \caption{A rule-guided feedback sequence: attributed live buffers identify tile and hoisting choices; once rescheduling reveals a vector bottleneck, the next update targets vector mapping or loop order.}
    \vspace{-0.10in}
    \label{fig:bottleneck_update_rounds}
\end{figure}

\section{Code Generation}
\label{sec:backend_codegen}

After search selects a transformation, STEP turns it into an executable program; CP-SAT's more detailed schedule is realized as a software pipeline with a prologue, recurring steady state, and epilogue. Trainium~2 NKI dependencies or \texttt{no\_reorder} regions express ordering~\cite{aws-nki}, while TPU Pallas supports tiled loops, pipelining, and asynchronous copies~\cite{jax-pallas,jax-pallas-tpu-pipelining}. This is how STEP's transformation and schedule become platform code.

Concretely, STEP lays out tiled loops and stages, defines logical buffer sizes and counts and single/double buffering, and specifies dependencies, access order, and overlap. The backend emits these choices as buffer declarations and engine operations. Together, the transformation and schedule determine which tile data are live, what can run concurrently, and how work moves among engines.

The vendor toolchain contributes at the physical-memory layer: it assigns addresses and placement and resolves exact allocation and reclamation cycles. STEP determines the program structure, buffer lifetimes and reuse, operation order, and overlap that shape execution. The toolchain realizes this software strategy on hardware; STEP supplies the transformation and schedule being optimized.

Hardware traces show this plan carries through to device execution. For three representative kernels, modeled and measured scratchpad-use timelines agree in 87--96\% of bins (Table~\ref{tab:schedule_realization}). This close agreement shows that the buffer and concurrency behavior shaped by STEP survives backend lowering and vendor compilation, grounding the reported performance in STEP's program-level decisions.

Porting STEP changes the mapping to platform primitives and the platform-specific legality, engine, DMA, buffer, and synchronization constraints, together with the code-emitting backend. The transformation search, scheduler, performance composition, and bottleneck-guided updates remain shared.

\section{Evaluation}
\label{sec:evaluation}

We evaluate STEP by asking whether joint search improves performance, which components explain the gains, whether the model predicts unseen kernels, and whether feedback makes search practical across NPUs.
\begin{figure*}[t]
    \centering
    \includegraphics[width=\textwidth]{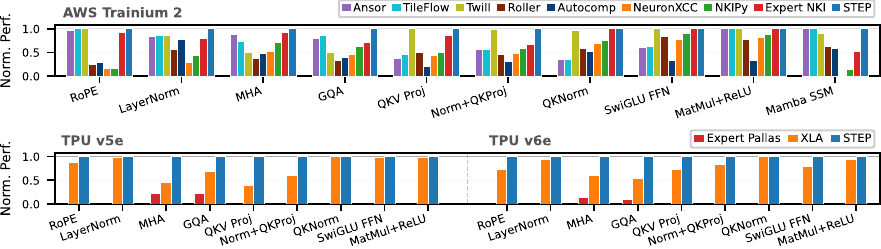}
    \vspace{-0.25in}
    \caption{{Normalized performance across three platforms. On Trainium~2, STEP outperforms academic optimizers Ansor/TileFlow/Twill/Roller/Autocomp by 1.4$\times$/1.4$\times$/1.2$\times$/2.0$\times$/2.5$\times$; over production compilers, it gains 2.1$\times$/1.4$\times$/1.3$\times$ on Trainium~2/TPU~v5e/v6e.}}
    \vspace{-0.04in}
    \label{fig:baselines}
\end{figure*}

\subsection{Experimental Methodology}
\label{sec:setup}

We evaluate STEP on three NPUs to examine whether its coupled
optimization and composable performance model generalize across
hardware architectures and programming interfaces.
AWS Trainium~2 serves as our primary platform for detailed analysis;
Google TPU v5e/v6e provide complementary architectures with
128$\times$128 and 256$\times$256 tensor units, respectively
~\cite{aws-trainium,google-tpu-v5e,google-tpu-v6e}.

Our ten workloads cover attention, normalization/projection,
feed-forward, and state-space computation: RoPE, LayerNorm, MHA,
GQA, QKV projection, Norm+QKProj, QKNorm, SwiGLU FFN, MatMul+ReLU,
and Mamba SSM~\cite{llama2,gpt2,attention,llama3,ngpt,mamba}.
STEP generates all evaluated kernels through its backends without
manual rewrites (Section~\ref{sec:backend_codegen}); maximum error
against reference outputs is below 0.2\%.
Performance denotes hardware-measured latency of the complete
generated kernel, with speedup defined as baseline latency divided by
STEP latency. Full-model serving experiments additionally report
device-side time to first-token logits (TTFT) and aggregate decoding
throughput in tokens/s.

For end-to-end serving, we evaluate Qwen-8B on Trainium~2 using
Hugging Face weights and automatically generated STEP kernels. The
model has 36 transformer layers and uses FP16 execution with FP32
RMSNorm. Prefill uses batch 1; decode uses batch 128 with a
pre-populated KV cache. Against the Hugging Face FP32 reference,
prefill top-1 agreement exceeds 99.8\%, and all 128 decode samples
agree with maximum logit error below 0.1\%.

\textbf{Baselines and comparison principles.}
We compare against three complementary classes of methods:
production compilers and expert implementations, academic
transformation/scheduling optimizers, and analytical or learned
performance models. Together, they distinguish the benefits of
kernel optimization, schedule-aware evaluation, and bottleneck-guided
search rather than relying on a single compiler baseline.

On Trainium~2, production baselines include NeuronXCC
(Neuron SDK 2.27), NKIPy, and Expert NKI kernels
~\cite{neuronxcc,nkipy,nxd-inference,aws-nki-library,aws-nki}.
Academic baselines include NKI-adapted Ansor, TileFlow, Twill, and Roller, alongside Autocomp. TPU baselines include XLA and hand-tuned Pallas
kernels under JAX 0.6.2, jaxlib 0.6.2, and libtpu 0.0.17
~\cite{ansor,tileflow,twill,xla-compiler,jax-pallas}.
Performance-model comparisons include LLMCompass, Ansor/AutoTVM,
and Roofline-based estimates.

\begin{figure*}[t]
    \centering
    \includegraphics[width=\textwidth]{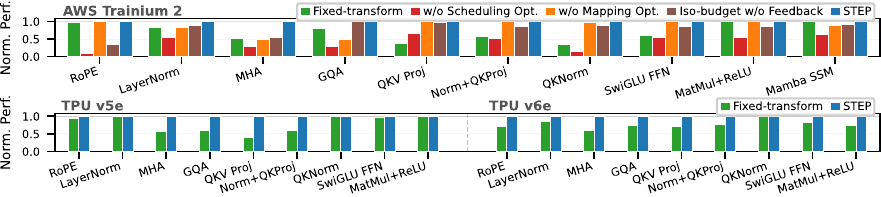}
    \vspace{-0.25in}
    \caption{Ablations across three platforms. \textbf{Fixed-transform.} selects transformations by aggregate score before scheduling; \textbf{w/o scheduling opt.} removes cross-tile overlap; \textbf{w/o mapping opt.} fixes engine assignments. {}Trainium~2 also includes an iso-budget search without bottleneck feedback.}
    \vspace{-0.04in}
    \label{fig:ablation}
\end{figure*}

\label{sec:academic_baseline_protocol}
We preserve each academic optimizer's core search strategy
while adapting its legal choices to the target NPU. Ansor retains
rule-based sketches, evolutionary search, and its learned cost model;
its NKI rules cover tiling, loop ordering, hoisting, and engine
mapping, including multilevel memory tiling and cross-iteration
software pipelining. Hardware compute-tile shapes remain ISA-fixed
for all methods, while memory tiles can group multiple primitives.
TileFlow retains its fusion/dataflow representation and iterative
mapping search. Twill retains its scheduling formulation and receives
transformations selected independently by aggregate score, as in
the fixed-transformation ablation (Figure~\ref{fig:ablation}).

All methods share workload shapes, hardware settings,
correctness checks, and final latency measurements, while retaining
their native search procedures. We use TVM~0.19.0 for Ansor/AutoTVM,
TileFlow v0.1 with its fusion/binding and GA/MCTS search, and
Twill's original scheduling formulation. LLMCompass uses its
official model with Trainium~2 parameters; Roofline uses
$T=\max(F/P,B/BW)$, where $F$ is floating-point operation count, $P$ is peak
floating-point throughput, $B$ is bytes transferred, and $BW$ is memory bandwidth, following
the standard Roofline form~\cite{roofline} with common calibrated rates and traffic.
Autocomp follows its original exploration loop with Opus~4.7.
Each optimizer receives a 30-minute per-kernel tuning budget,
including candidate generation, compilation, failed attempts,
and correctness checks; methods may terminate earlier upon
convergence. All final kernels are independently remeasured
under identical timing controls.

To prevent evaluation leakage, platform calibration uses only
the primitive microbenchmarks in Section~\ref{sec:model_construction}.
No evaluation workload, search candidate, or agent-generated
validation kernel contributes to the cost table, which remains
frozen throughout search.

For the cost-model comparison in
Figure~\ref{fig:positioning_evidence}(c), we sample 300 legal
transformation candidates per workload, deduplicate generated kernels,
and measure them with the same NKI backend and STEP-optimized
schedules. Candidates are mapped to TVM loop representations with
engine-mapping features; Ansor/AutoTVM retain their feature
extractors, XGBoost models, and default hyperparameters.
Five-fold cross-validation (240 training/60 testing candidates),
repeated over five seeds, produces out-of-fold Spearman correlations.
STEP uses only its independent primitive calibration, never these
candidate measurements.

Finally, the H100 comparison in
Figure~\ref{fig:positioning_evidence}(a,b) is a controlled
architectural motivation study, not a STEP GPU evaluation.
Within each platform, we fix the attention algorithm,
transformations, and mapping while varying software-pipeline
overlap depth from 1 to 4. Latency varies by 1.3$\times$ on H100
versus 3.3$\times$ on Trainium~2, illustrating why explicit
scheduling has a larger impact on the studied NPU.
Platform-specific engine activity metrics are not directly equated.

\subsection{STEP Performance}
\label{sec:performance}

Figure~\ref{fig:baselines} compares STEP against production compilers,
expert kernels, and academic optimizers. On Trainium~2, STEP achieves
2.1$\times$, 1.7$\times$, and 1.2$\times$ geomean speedups over
NeuronXCC, NKIPy, and Expert NKI, respectively. Against Ansor,
TileFlow, Twill, Roller, and Autocomp, the speedups are
1.4$\times$, 1.4$\times$, 1.2$\times$, 2.0$\times$, and 2.5$\times$.
These comparisons span transformation search, dataflow mapping,
scheduling, analytical modeling, and agent-based optimization
under the protocol in Section~\ref{sec:setup}.

The workload-level results reveal
where STEP's advantage arises. Ansor, TileFlow, and Twill approach STEP's
performance on simple compute-intensive kernels, while larger gaps appear in
heterogeneous fusions such as \textit{MHA}, \textit{GQA},
\textit{Norm+QKProj}, and \textit{Mamba SSM}, where each baseline addresses
only part of the coupled problem: Ansor's cost-guided search cannot capture
schedule-dependent overlap, TileFlow does not explore the resulting
intra-core schedules, and Twill schedules fixed transformations without
feeding bottlenecks back into transformation selection. The near-parity on
simple kernels supports methodological rather than porting differences.
The same holds for Roller and Autocomp. Roller's roofline-based model
cannot capture multi-engine overlap, and its tiling-centric search leaves out
the loop-order, hoisting, and mapping choices that STEP co-optimizes.
Autocomp lacks an explicit performance model, so failed or incorrect
LLM-generated candidates consume much of its tuning budget. STEP instead
evaluates every transformation under an explicit multi-engine schedule.

On TPU~v5e/v6e, STEP achieves 1.4$\times$/1.3$\times$ geomean
speedups over XLA. The evaluation covers nine workloads,
excluding \textit{Mamba SSM} because Pallas lacks the required
\texttt{scan}-style lowering. STEP also exceeds hand-tuned Pallas
flash attention on \textit{MHA}/\textit{GQA}, where fixed
transformations do not consistently suit both TPU generations.
These results show that the benefits extend beyond Trainium~2
and its NKI programming interface.

Table~\ref{tab:qwen_serving} shows that, relative to NeuronXCC,
STEP reduces time to first-token logits by 1.2--2.3$\times$ and raises
decode throughput by 1.3--1.8$\times$, with the largest gains at
context length 4096. These full-model results show that STEP's
kernel-level improvements translate into serving benefits.

\begin{table*}[t]
\centering
\small
\caption{{}Full-model Qwen-8B serving on Trainium~2 against the AWS vendor deployment path (NeuronXCC).}
\vspace{-0.04in}
\label{tab:qwen_serving}
\setlength{\tabcolsep}{5pt}
\begin{minipage}[t]{0.47\textwidth}
\centering
\textbf{(a) Prefill TTFT (batch 1)}\\
\begin{tabular}{r r r c}
\toprule
Seq. len. (S) & STEP (ms) & NeuronXCC (ms) & Speedup \\
\midrule
512  & 117.3  & 137.8  & 1.2$\times$ \\
1024 & 243.8  & 367.1  & 1.5$\times$ \\
2048 & 503.3  & 891.8  & 1.8$\times$ \\
4096 & 1137.9 & 2648.8 & 2.3$\times$ \\
\bottomrule
\end{tabular}
\end{minipage}
\hfill
\begin{minipage}[t]{0.47\textwidth}
\centering
\textbf{(b) Decode throughput (batch 128)}\\
\begin{tabular}{r r r c}
\toprule
KV len. (C) & STEP (tok/s) & NeuronXCC (tok/s) & Speedup \\
\midrule
512  & 1681 & 1173 & 1.4$\times$ \\
1024 & 1253 &  968 & 1.3$\times$ \\
2048 &  854 &  634 & 1.4$\times$ \\
4096 &  504 &  274 & 1.8$\times$ \\
\bottomrule
\end{tabular}
\end{minipage}
\vspace{-0.04in}
\end{table*}
\subsection{Transformation--Scheduling Coupling Case Study}
\label{sec:case_study}

In a controlled fused-attention sweep, we vary tile coarseness and schedule overlap to test whether either choice can be optimized alone.
\begin{figure*}[!t]
    \centering
    \includegraphics[width=0.93\textwidth]{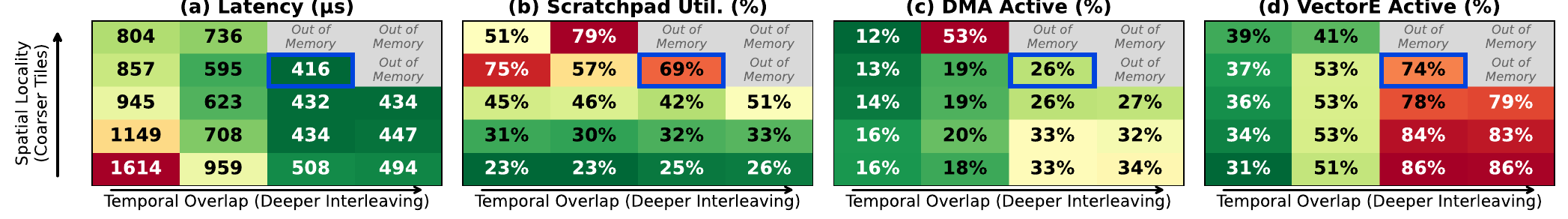}
    \vspace{-0.1in}
    \caption{Trainium~2 attention landscape over memory-tile coarseness and scheduling overlap. The interior optimum balances latency, scratchpad, DMA, and vector activity; grey cells exceed capacity.}
    \vspace{-0.04in}
    \label{fig:case_study}
\end{figure*}

Figure~\ref{fig:case_study} sweeps coarseness and overlap for fused QK matmul, online softmax, and PV matmul~\cite{flashattention}. Coarser tiles improve reuse and reduce DMA but increase live scratchpad; deeper overlap raises concurrent demand and may exceed capacity. At shallow overlap, coarse tiles improve Vector Engine activity; at deeper overlap, they reduce repeated softmax rematerialization. Neither locality-only scoring nor a fixed transformation captures this balance, so STEP evaluates both and retains causes for updates.

\subsection{Why Coupled Search Helps}
\label{sec:staged}
\label{sec:temporal_mapping}

Figure~\ref{fig:ablation} examines why transformation search and
scheduling must be coupled. The \emph{Fixed-transform} baseline
selects transformations using aggregate scores before scheduling,
yielding 1.3$\times$ higher latency across platforms: scheduling
cannot recover overlap opportunities lost to fixed tile and buffer
choices. Removing cross-tile overlap or engine-mapping search
further increases geomean latency by 2.3$\times$ and 1.1$\times$.

To isolate the benefit of feedback, we also compare against
an \emph{iso-budget w/o feedback} baseline with identical
transformation space, performance model, scheduler, and CP-SAT
budget. Since exhaustively scheduling all transformations would
take days, this baseline instead schedules the aggregate-score
top-$k$ candidates, where $k$ equals STEP's CP-SAT calls per
workload, and selects the fastest.
Without feedback, latency is 1.3$\times$ STEP's geomean,
with larger gaps on complex multi-engine fusions.
Aggregate scores are inexpensive but miss schedule-dependent overlap;
CP-SAT captures it but is too costly to apply exhaustively.
STEP uses each CP-SAT result not only to evaluate a candidate,
but also to guide subsequent transformations through bottleneck
feedback, making better use of the same scheduling budget
(Figure~\ref{fig:ablation}).

\subsection{Model Fidelity and Bottleneck Attribution}
\label{sec:model_accuracy}

STEP relies on its model not only to rank transformations but also
to identify bottlenecks that guide subsequent search. We therefore
evaluate three properties: prediction accuracy on unseen kernels,
agreement with hardware resource behavior, and the usefulness of
bottleneck attribution.

\begin{figure}[t]
    \centering
    \includegraphics[width=\columnwidth]{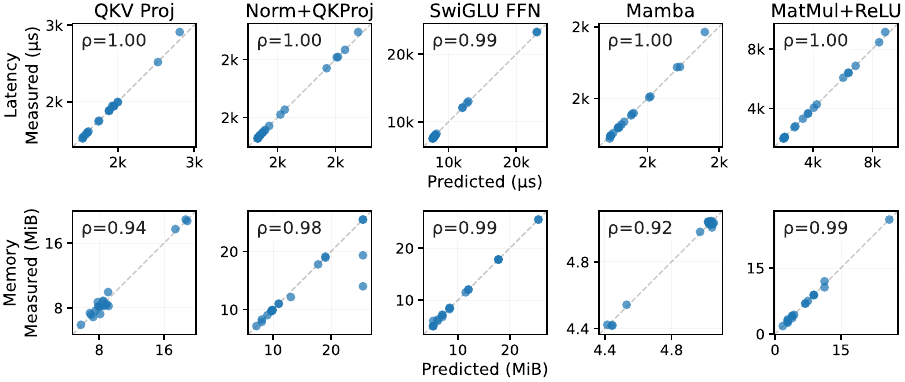}
    \vspace{-0.2in}
    \caption{Predicted versus hardware-measured kernel latency (top)
    and peak scratchpad usage (bottom) across five workloads.
    Each panel contains 20 randomly sampled transformations,
    evaluated under their optimized schedules.
    Dashed lines indicate perfect agreement.}
    \label{fig:simulator_correlation}
    \vspace{-0.08in}
\end{figure}

\textbf{Prediction accuracy and generalization.}
We first sample 20 legal transformations per workload across five
workloads, optimize their schedules, and compare model predictions
with hardware measurements (Figure~\ref{fig:simulator_correlation}).
Latency ranking achieves Spearman $\rho=0.99$--$1.00$, while peak
scratchpad usage achieves $\rho=0.92$--$0.99$. Three independent
sampling seeds yield consistent results, showing that accuracy
is not specific to the plotted candidates.

To evaluate modeling generalization beyond ten evaluation workloads, we prompt
Opus~4.7 with AWS NKI library examples and NKI documentation to implement
real-world workloads under diverse shapes, layouts, and configurations,
without STEP access. We retain 240 NKI kernels passing correctness
checks, then independently compare STEP's modeling of these 240 NKI kernels against hardware measurements, without using these kernels for test-time calibration
or further search. The model achieves latency-ranking $\rho=0.97$ and
5.5\% mean absolute relative latency error.

\textbf{Composition under concurrent execution.}
Unlike hardware-managed execution, NPUs expose explicit engine operations
and data dependencies, with limited dynamic scheduling and predictable
primitive costs. Thus, modeling engine contention, dependencies, and
DMA--compute overlap enables accurate composition without profiling
every operation combination. On 240 independent kernels, hardware
traces show 2.22 simultaneously busy engines on average; serially
summing primitive costs overpredicts latency by 2.2$\times$, whereas
STEP's schedule-aware model achieves 5.5\% mean relative error.

\label{sec:hardware_bottlenecks}
\textbf{Hardware resource fidelity.}
Beyond latency, we compare the model's resource diagnoses against
hardware traces. The longest-busy engine (tensor, vector, scalar,
or DMA) agrees for 98\% of searched candidates across ten workloads
and 233/240 (97.1\%) independent kernels.
Table~\ref{tab:schedule_realization} further examines three kernels
with distinct bottlenecks, comparing engine busy time, data movement,
and scratchpad occupancy over time.

\begin{table*}[t]
\centering

\small
\caption{{
Model versus hardware resource measurements on Trainium~2,
covering tensor-, DMA-, and scalar-bound kernels.
Values are STEP modeling/measurement; parentheses give signed
error relative to hardware. Scratchpad timeline agreement
is evaluated over 150 time bins.}}
\label{tab:schedule_realization}
\setlength{\tabcolsep}{4pt}
\begin{tabular}{l c c c}
\toprule
Metric & MatMul (Tensor) & QKV Proj (DMA) & SwiGLU (Scalar) \\
\midrule
Bottleneck engine busy time ($\mu$s)
& 2,439.9 / 2,440.7 ($-0.0\%$)
& 1,558.5 / 1,519.2 ($+2.6\%$)
& 414.0 / 415.2 ($-0.3\%$) \\
Scratchpad traffic (MB)
& 415.24 / 415.34 ($-0.02\%$)
& 553.65 / 553.72 ($-0.01\%$)
& 138.41 / 138.45 ($-0.02\%$) \\
DMA Transfer requests
& 1,584 / 1,584
& 1,056 / 1,056
& 528 / 528 \\
Scratchpad timeline agreement
& 96\% & 93\% & 87\% \\
Kernel latency error
& $-0.2\%$ & $+3.6\%$ & $-4.0\%$ \\
\bottomrule
\end{tabular}
\end{table*}

\label{sec:resource_sensitivity}
\textbf{Bottleneck sensitivity.}
Identifying a busy engine is useful only if it meaningfully limits
performance. We select six intermediate search states spanning
tensor, scalar, and DMA bottlenecks. Keeping each DAG unchanged,
we separately increase each resource's modeled service rate by
10\% and recompute latency. As Table~\ref{tab:resource_sensitivity}
shows, accelerating the attributed bottleneck reduces modeled
latency by 7.4--8.9\%, versus at most 0.9\% for other resources.
Thus, attribution identifies the most performance-sensitive
resource, rather than merely reporting engine utilization.

\begin{table}[t]
\centering

\footnotesize
\caption{{
Modeled latency reduction from a 10\% increase in one
resource's service rate. Bottleneck: attributed resource;
Other: largest response among remaining resources.
A/B are distinct search states.}}
\label{tab:resource_sensitivity}
\setlength{\tabcolsep}{3pt}
\begin{tabular}{l l r r}
\toprule
Kernel / stage & Bottleneck & Bottleneck & Other \\
\midrule
MatMul+ReLU / matmul & Tensor & 7.4\% & 0.4\% \\
SwiGLU / down\_proj & Tensor & 7.9\% & 0.9\% \\
SwiGLU / swiglu (A) & Scalar & 7.9\% & 0.1\% \\
SwiGLU / swiglu (B) & Scalar & 8.5\% & 0.6\% \\
QKV Proj / weight\_sum & DMA & 8.9\% & 0.0\% \\
MatMul+ReLU / bias\_relu & DMA & 8.7\% & 0.5\% \\
\bottomrule
\end{tabular}
\end{table}
\subsection{Case Study: Feedback-Guided Optimization}
\label{sec:matmul_case}

Figure~\ref{fig:simple_demo} measures every accepted step of STEP's search for a Trainium~2 MatMul on hardware. First, each update follows the current diagnosis rather than a fixed recipe: in the first round, moving W's hoist level from 3 to 2, enlarging the N tile, and hoisting X are modeled at 1,953.1, 2,133.7, and 2,360.8\,$\mu$s, all losing to swapping the M/N loops with W hoisted (1,088.7\,$\mu$s). Second, the bottleneck moves: DMA stays critical for two more rounds, now on X loads, until the second M-tile doubling makes the Tensor engine critical (96.4\% busy); the final update then compacts the fragmented Tensor stream instead of reducing traffic. Third, modeled latencies (2,060.9$\rightarrow$913.8\,$\mu$s) track measurements (1,884.0$\rightarrow$918.6\,$\mu$s) and preserve their order at every step. STEP stops when the best of ten final-round candidates improves by only 0.13\% with the Tensor engine nearly saturated, yielding a 2.1$\times$ measured speedup.

\subsection{Search Efficiency and Cost}
\label{sec:compile_time}

STEP reduces search cost at three levels: the model replaces
device profiling for each candidate, bottleneck feedback reduces
the number of candidates explored, and reduced-window scheduling
keeps each model evaluation cheap. We quantify each level below.

\begin{figure*}[t]
    \centering
    \begin{minipage}[t]{0.45\textwidth}
        \centering
        \includegraphics[width=\textwidth]{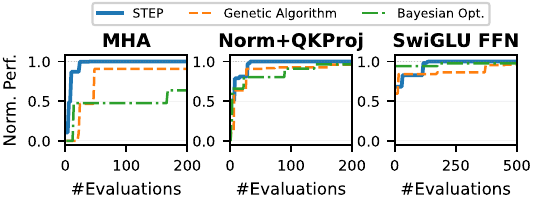}
        {\footnotesize (a) Search convergence versus genetic and
        Bayesian optimization.\par}
    \end{minipage}
    \hfill
    \begin{minipage}[t]{0.45\textwidth}
        \centering
        \includegraphics[width=\textwidth]{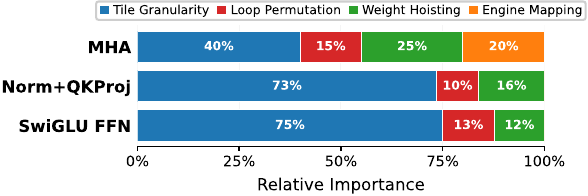}
        {\footnotesize (b) Contribution of different transformation
        updates across workloads.\par}
    \end{minipage}
    \vspace{-0.04in}
    \caption{Search behavior on representative Trainium~2 workloads:
    (a) solution quality versus evaluations; (b) relative
    importance of transformation updates.}
    \vspace{-0.06in}
    \label{fig:search_analysis}
\end{figure*}

\textbf{Evaluation cost.}
Hardware profiling requires kernel generation, compilation, device
execution, and trace collection for every candidate, whereas STEP
evaluates candidates with its frozen primitive cost table and no
test-time device execution or time-consuming further profiling process. Including all costs, STEP evaluates
candidates 485--1,642$\times$ faster per workload (859$\times$
geometric mean). To account for the full search, we replay the same
4,792 candidate evaluations across the ten evaluation workloads, none
of which is used in calibration, under both protocols
(Table~\ref{tab:search_cost_accounting}): STEP takes
\textbf{54.9\,s versus 9.6\,h}, a 630$\times$ reduction with zero
test-time device runs. Even charging the full 8-minute calibration to
these ten workloads yields only 8.9 minutes in total; calibration is
reusable across workloads and never uses test candidates
(Section~\ref{sec:model_construction}).

\begin{table}[t]
\centering

\small
\caption{{}Equal-candidate evaluation cost on Trainium~2,
with one-time calibration reported separately.
All ten evaluation workloads are excluded from calibration.}
\vspace{-0.04in}
\label{tab:search_cost_accounting}
\setlength{\tabcolsep}{3.5pt}
\resizebox{\columnwidth}{!}{%
\begin{tabular}{l r r r}
\toprule
Protocol & Evaluations & Elapsed time & Device runs \\
\midrule
One-time calibration & 151 primitives & 8 min & 151 \\
STEP evaluation & 4,792 & 54.9 s & 0 \\
Hardware profiling & 4,792 & 9.6 h & 4,792 \\
\bottomrule
\end{tabular}%
}
\vspace{-0.06in}
\end{table}

\textbf{Search convergence.}
Bottleneck feedback further reduces how many candidates must be
evaluated. Figure~\ref{fig:search_analysis}(a) shows bottleneck-guided
search reaching high-quality configurations faster than genetic and
Bayesian search, using hundreds of candidates per workload from spaces up to
23.3 million. Update importance varies by workload (Fig.~\ref{fig:search_analysis}(b)):
MHA benefits from coordinated changes, while SwiGLU FFN mainly
benefits from tile-shape updates.

\textbf{Reduced-window scheduling.}
Explicit CP-SAT scheduling could itself become expensive as
kernel iteration counts grow. STEP instead solves a short
window until a stable recurring schedule emerges, then
extends that pattern across the kernel.
Table~\ref{tab:cp_efficiency} compares this approximation
with full-window scheduling on five workloads. Windows of
only $H^\ast=2$--4 iterations achieve identical latency
on three workloads and remain within 1.1\% on the others,
while reducing solve time by up to 3,300$\times$.

\begin{table}[t]
\centering

\small
\caption{{}Reduced-window versus full-window CP-SAT scheduling
on Trainium~2. $H^\ast$ is the smallest window yielding a
stable recurring pattern; latency gap is relative to the
full-window solution.}
\vspace{-0.05in}
\label{tab:cp_efficiency}
\setlength{\tabcolsep}{4pt}
\resizebox{0.9\linewidth}{!}{
\begin{tabular}{l r r c r r}
\toprule
Workload & Tiles & Stages & $H^\ast$ &
Latency gap & Solve time (s) \\
 & & & & (\%) & Short / full \\
\midrule
MHA         & 256 & 8  & 3 & 0.0 & 0.011 / 27.2 \\
QKV Proj    & 128 & 7  & 2 & 0.0 & 0.007 / 1.5 \\
Norm+QKProj & 256 & 12 & 3 & 0.2 & 0.018 / 60.2 \\
QKNorm      & 64  & 18 & 4 & 1.1 & 0.021 / 60.1 \\
SwiGLU FFN  & 32  & 15 & 2 & 0.0 & 0.007 / 0.03 \\
\bottomrule
\end{tabular}
}
\vspace{-0.04in}
\end{table}

Together, model-based evaluation removes device runs, feedback
avoids unnecessary candidates, and reduced-window CP-SAT keeps each
evaluation inexpensive.

\section{Related Work}
\label{sec:related_work}

\textbf{Transformation search and performance modeling.}
Compiler frameworks express loop transformations, fusion, layout, and mapping~\cite{halide,tvm,tiramisu,triton}.
TensorIR supports tensorization-aware optimization~\cite{tensorir}; Roller constructs hardware-aligned tiles, while Welder coordinates intra- and inter-operator reuse through a tile graph~\cite{roller,Welder}.
Learned cost models guide program search~\cite{ansor,autotvm}, while analytical models and dataflow frameworks estimate computation, memory traffic, and mapping costs~\cite{roofline,timeloop,maestro,cosa,tileflow,set-isca23,tangram,atomic-dataflow,llmcompass}.
STEP evaluates transformed programs together with their multi-engine schedules, tracing critical operations and buffer pressure back to the transformation choices that produced them.

\textbf{Execution scheduling and GPU orchestration.}
Software and modulo scheduling optimize instruction overlap under dependency and resource constraints~\cite{lam1988software,rau1994iterative,huff1993lifetime}.
Dataflow scheduling and GPU orchestration exploit parallelism among execution units~\cite{streamhls2025,rammer,flashattention3}.
Twill and Tawa automate software pipelining and warp specialization for asynchronous GPU execution~\cite{twill,tawa}.
STEP studies the coupling between transformation search and scheduling on software-managed NPUs, where tiling, hoisting, and engine mapping change the operation DAG, buffer lifetimes, and feasible overlap.

\textbf{Trainium-targeted optimization.}
Axe provides a unified layout abstraction and compiler for heterogeneous hardware, including Trainium~\cite{axe}.
Autocomp uses LLMs to plan and implement kernel optimizations, guided by hardware correctness and performance feedback~\cite{autocomp}.
STEP uses an analytical model of explicit schedules to evaluate candidates and guide transformation search.
Its schedule-derived diagnoses can complement both layout compilation and LLM-driven optimization.

\textbf{NPU compilers, programming stacks, and profiling.}
NeuronXCC, XLA, and AKG provide graph and loop optimization~\cite{neuronxcc,xla-compiler,akg}.
NKI, Pallas, and MLIR-AIR expose kernel-level control over memory and execution~\cite{aws-nki,jax-pallas,mlir-air}.
Optimized kernels and libraries encode specialized data-movement and execution strategies~\cite{flashattention,flashinfer,openxla-tokamax,aws-nki-library}.
STEP uses NKI and Pallas for code generation, with transformation and scheduling choices guided by its performance model and bottleneck analysis.

\section{Conclusion}
\label{sec:conclusion}
On software-managed NPUs, the schedule is part of a kernel's performance, so a transformation should be judged by the schedules it enables. The explicit operations, dependencies, and buffers that make this coupling hard also make it composable: STEP evaluates candidates 859$\times$ faster than profiling while preserving rankings, outperforms vendor compilers by 1.3--2.1$\times$ and NKI-adapted academic baselines by up to 2.5$\times$, and improves full-model Qwen-8B TTFT and decode throughput by up to 2.3$\times$ and 1.8$\times$. As accelerators expose more control to software, performance models should explain bottlenecks, not merely predict latency.

\vspace{-4pt}\section*{Acknowledgment}
This work was supported in part by the BoT Fellowship, JUMP 2.0, and all CDSC industry partners.

\clearpage
\bstctlcite{IEEEexample:BSTcontrol}
\bibliographystyle{IEEEtranS}
\bibliography{sample-base}

\section*{AI Use}
AI-based assistants were used to polish the language of this manuscript (grammar, wording, and readability) and to help identify relevant prior work during the literature search. All technical content, including the methodology, implementation, experiments, results, and conclusions, was produced by the authors. The authors checked every suggested reference and take full responsibility for the content of the paper.

\end{document}